\documentclass[11pt,letterpaper]{article}
\usepackage[T1]{fontenc}
\usepackage{amsmath,amssymb,amsthm,mathpazo}
\usepackage[scaled=.92]{helvet}
\usepackage{microtype,booktabs,xcolor}
\definecolor{ink}{RGB}{28,47,80}
\definecolor{sea}{RGB}{0,96,93}
\usepackage[colorlinks=true,linkcolor=ink,citecolor=sea,urlcolor=sea,
 pdfauthor={Jiachen Ren},pdftitle={Polynomial-size families of balanced chains}]{hyperref}
\newtheorem{theorem}{Theorem}
\newtheorem{lemma}[theorem]{Lemma}
\newtheorem{corollary}[theorem]{Corollary}

\newcommand{\F}{\mathcal F}
\newcommand{\Pp}{\mathcal P}
\newcommand{\Qq}{\mathcal Q}
\newcommand{\head}[1]{\par\medskip\noindent{\sffamily\bfseries\color{ink}#1}\enspace}
\newcommand{\doi}[1]{\href{https://doi.org/#1}{doi:#1}}
\newcommand{\refnamefont}[1]{\textsf{\bfseries\color{ink}#1}}
\newcommand{\sect}[1]{\section{\texorpdfstring{\refnamefont{#1}}{#1}}}
\begin{document}
\setlength{\abovedisplayskip}{8pt plus 1pt minus 1pt}
\setlength{\belowdisplayskip}{8pt plus 1pt minus 1pt}
\thispagestyle{empty}
\noindent{\sffamily\bfseries\fontsize{21}{24}\selectfont\color{ink}
Polynomial-size families of balanced chains\par}
\vspace{7pt}
\noindent{\color{sea}\rule{.125\textwidth}{1.6pt}}\par
\smallskip\noindent{\sffamily\bfseries Jiachen Ren}\par
\smallskip\noindent{\small Southwest Petroleum University, China\quad
\href{https://orcid.org/0009-0003-6606-5413}{ORCID 0009-0003-6606-5413}}\par
\smallskip\noindent{\normalsize\sffamily\color{sea}First released on Zenodo, 16 December 2026\quad
\doi{10.5281/zenodo.25281707}}\par

\begin{abstract}
How many subsets of an $n$-element set suffice to contain a balanced
chain for every balanced signing? We answer the polynomial-size question
of Fabris, Limaye, Srinivasan and Yehudayoff. For every positive even $n$
we construct a single family of $O(n^{2+\log_2 56})$ sets. For each
assignment of equally many $+1$ and $-1$ signs, the family contains
a chain from the empty set to the full set that adds one element at a time
and keeps the absolute sum of the signs at most one. Insertions can
alternate between two prescribed equal sides. Two staggered interval
grids let us bound a second moment separately for each possible number
of positive signs on the first side. Lean verifies the existence and size bound. Over any infinite field the
same asymptotic bound on the number of vertices suffices for a multilinear
algebraic branching program of full coefficient rank across every balanced
partition. Thus full rank alone cannot force superpolynomial size.
\end{abstract}

\sect{How many sets do the chains need?}

Write $n=2d$ with $d\ge1$. A signing $\chi:X\to\{-1,1\}$ of an $n$-element
set is balanced if $\sum_{x\in X}\chi(x)=0$. We seek a single family
$\F\subseteq 2^X$ in which every balanced signing admits a chain
\[
  \varnothing=S_0\subset S_1\subset\cdots\subset S_n=X,\qquad
  |S_i|=i,\qquad \Big|\sum_{x\in S_i}\chi(x)\Big|\le 1.
\]
Call this a 1-balanced-chain set system, following \cite[Definition 2]{flsy}.
The even prefixes must have sum zero. Thus the two insertions in each
consecutive pair, starting with the first two, have opposite signs.

A single order serves exactly $2^d$ of the $\binom{2d}{d}$ balanced
signings. Exponentially many orders are therefore necessary. Two orders
can share a prefix \emph{set} even when they list its elements differently.
In a branching program their paths can then meet at a single vertex.
How few distinct sets can accommodate all the required orders?

\begin{theorem}\label{thm:main}
For every fixed decomposition $X=L\sqcup R$ with $|L|=|R|=d$, there
is a 1-balanced-chain set system of size $O(n^{2+\log_2 56})$. Every balanced
signing has a witnessing chain that inserts alternately from $L$ and $R$,
starting in $L$. A randomized polynomial-time construction succeeds
simultaneously for all signings with probability $1-\exp(-\Omega(n))$.
\end{theorem}

Fabris, Limaye, Srinivasan and Yehudayoff \cite[Theorem 7 and \S1.3]{flsy}
gave an $n^{O(\log n/\log\log n)}$ upper bound and asked whether a
polynomial bound holds. Our exponent is $2+\log_2 56\approx7.8074$.
The quadratic lower bound leaves room to improve the exponent even
without prescribing the sides (Section~\ref{sec:questions}).

\newpage
\head{The rank question.}
For a multilinear polynomial $P$, split the variables into two sets of size
$d$. Index the rows and columns of a matrix by squarefree monomials on
the respective sides. Entry $(u,v)$ is the coefficient of $uv$ in $P$.
Full rank means that the minimum rank over all splits is $2^d$.
Can this property, used
in lower bounds for multilinear formulas \cite{raz}, force superpolynomial
size for multilinear algebraic branching programs?

Such a program computes a sum of products of affine linear edge labels
along source-to-sink paths in a directed acyclic graph. On each path the
labels have disjoint variable supports. We count vertices.

\begin{corollary}\label{cor:rank}
Over any infinite field there is a full-rank multilinear polynomial in
$n$ variables computed by a multilinear algebraic branching program
with $O(n^{2+\log_2 56})$ vertices.
\end{corollary}
\begin{proof}
We adapt the discrepancy-one construction of \cite[Theorem 24]{flsy},
using a separate parameter for each edge. Take the even-sized members
of $\F$ from Theorem~\ref{thm:main} as vertices. Draw an edge $e$
from $S$ to $S\cup\{i,j\}$ whenever both sets occur and $i,j$ are distinct
and outside $S$. Label it $a_e(x_i+x_j)$. Keep only the vertices and
edges on paths from $\varnothing$ to $X$. Each path uses disjoint pairs.

Fix a split, give its two sides opposite signs and take the even prefixes
of a witnessing chain. Set the parameters on this path to one and all
others to zero. Every pair crosses the split. Choosing a monomial on
one side forces exactly the complementary choices on the other, so
the coefficient matrix of the product of the pair sums is a permutation
matrix. Each split therefore gives a nonzero determinant polynomial in
the parameters. Their finite product is nonzero. Over an infinite field
it has a nonzero value at some point, giving one choice of parameters
for all splits with at most $|\F|$ vertices.
\end{proof}

In complementary work, Zhu, Ren and Liu \cite[Corollary 3.3]{zrl} give a construction for general
discrepancy that processes one variable per step. At discrepancy one it
uses at most $3|\F|$ vertices and $O(n|\F|)$ edges. In an interval program,
the positions processed so far must form an interval of a fixed permutation.
Each summand may use its own permutation. Even so, their Theorem~1.1
shows that over any infinite field the minimum total vertex count for a
sum of interval programs achieving full rank is $2^{\Theta(n^{1/3})}$.

\head{Proof strategy.}
Kush \cite{kush} withdrew an earlier proposal after a gap emerged in
Lemma~4.1. A probability bound there need not hold given earlier moves.
We compare two complete plans, fixing their indices before drawing
the permutations they share.

Identify each side with $S=\{0,\ldots,d-1\}$. Let $x$ indicate the
positive signs on $L$ and $y$ the negative signs on $R$. Balance says
$|x|=|y|$, where weight counts ones. Orders $A,B:S\to S$ work exactly when
\begin{equation}\label{eq:pair}
              x(A(t))=y(B(t)) \qquad(t\in S).
\end{equation}
At time $t$ insert $L_{A(t)}$ and then $R_{B(t)}$. For $x=1010$ and
$y=0011$, the orders $(0,1,2,3)$ and $(2,0,3,1)$ both read $1010$.
Swapping the first two matched pairs changes the first prefix but
preserves the set after four insertions.

We generate orders recursively. A prefix set depends on choices along
one branch of each recursion. Complete orders can vary throughout both
trees. We use this freedom to match words even at rare weights, while
keeping the number of distinct prefix sets small.

\newpage
\sect{Two collections of orders}\label{sec:trees}

Let $h\ge0$ be the least integer for which $M=3\cdot 2^h\ge d$. Take the
left and right roots to be the intervals
\[
       I_L=[0,M),\qquad I_R=[-M/3,5M/3).
\]
Bisect each interval down to length three. Intersect all nodes with
$[0,d)$, remove empty nodes and suppress unary nodes. Each surviving
split retains its original midpoint and scale. The tips have between one
and three slots. The heights are at most $h$ and $h+1$, respectively.
All intervals here denote their integer slots.

\begin{center}
\setlength{\unitlength}{1pt}
\begin{picture}(346,75)
\normalsize\sffamily
\put(0,51){\makebox(32,14)[r]{\color{ink}Left}}
\put(0,23){\makebox(32,14)[r]{\color{sea}Right}}
\color{ink}
\put(44,49){\framebox(84,18){3}}
\put(128,49){\framebox(84,18){3}}
\put(212,49){\framebox(84,18){3}}
\put(296,49){\framebox(28,18){1}}
\color{sea}
\put(44,21){\framebox(56,18){2}}
\put(100,21){\framebox(84,18){3}}
\put(184,21){\framebox(84,18){3}}
\put(268,21){\framebox(56,18){2}}
\color{black!55}
\multiput(44,14)(28,0){11}{\line(0,-1){3}}
\put(44,14){\line(1,0){280}}
\put(44,0){\makebox(0,9){\normalsize 0}}
\put(100,0){\makebox(0,9){\normalsize 2}}
\put(128,0){\makebox(0,9){\normalsize 3}}
\put(184,0){\makebox(0,9){\normalsize 5}}
\put(212,0){\makebox(0,9){\normalsize 6}}
\put(268,0){\makebox(0,9){\normalsize 8}}
\put(296,0){\makebox(0,9){\normalsize 9}}
\put(324,0){\makebox(0,9){\normalsize 10}}
\end{picture}\par
\smallskip
\parbox{.92\linewidth}{\small\textbf{Figure 1.} Terminal intervals for
$d=10$, $M=12$. The entries are sizes. Internal boundaries lie at
$3,6,9$ on the left and $2,5,8$ on the right. Merging adjacent intervals
on either side preserves the absence of a common internal boundary.}
\end{center}

\head{Sampling the collection.}
Use $b=7$ on the left and $b=8$ on the right. At an internal node receiving a
list of labels, store $b$ independent uniform permutations of its positions.
Each option permutes the list and passes the first part to the first child
and the remainder to the second, according to the child sizes. For
\emph{each option} store fresh independent child collections, even if two
options happen to give identical lists. At a tip allow every order of the
incoming labels. Sample the two sides independently and denote the whole
store by $D$.

\head{Choosing an order.}
A plan chooses one option at every visited internal node, recurses on
both children of that option and chooses a permutation at each tip.
Concatenate the two child orders in time order. A uniform plan makes
these choices independently and uniformly. The shape and tip sizes do
not depend on the stored permutations. Consequently the space of plans
is fixed before $D$ is drawn. A joint plan chooses the two sides independently.

\begin{lemma}\label{lem:prefix}
In a tree of height at most $a$ with $b$ options, each fixed prefix
length gives at most $8b^a$ distinct sets for every realized store.
\end{lemma}
\begin{proof}
A tip has at most eight subsets. At a split, for each option at most
one child has a partially included prefix. A wholly included child
contributes its fixed label set, independently of its internal order.
Induction gives the bound, including the empty and full lengths.
\end{proof}

For a fixed length in the alternating order, the two prefix lengths
are prescribed. Multiplying the two bounds gives $O(56^h)$ sets.
There are $n+1$ lengths. If one random trial covers each given signing
with probability bounded below by an absolute constant, $O(n)$
independent trials will suffice for all signings. These are the two
factors of $n$ in Theorem~\ref{thm:main}. We turn to the probability
bound, where the dependence of the orders on a shared store matters.

\newpage
\sect{A second moment for each color count}\label{sec:moment}

For a joint plan $i$ write $A_i,B_i$ for the two orders from $D$ and
$g_i=B_i A_i^{-1}$ for the induced matching. Products act right to left.
In a trial also draw independent uniform relabelings $u,v$ of $S$ for
the two sides. Use all orders $u A_i,v B_i$ from that trial. Fix two
words of weight $m$ and put $H_m=\binom dm$. Let $Z$ be the fraction
of joint plans in the trial solving \eqref{eq:pair}. Define
\[
       N_m(g)=\#\{w:S\to\{0,1\}: |w|=m,\ w\circ g=w\}.
\]
For independent uniform plans $i,j$ evaluated on the \emph{same} store,
\begin{equation}\label{eq:mom}
 \mathbb E Z=H_m^{-1},\qquad
 \mathbb E Z^2=H_m^{-2}\,\mathbb E_{D,i,j}N_m(g_i^{-1}g_j).
\end{equation}
Indeed $x\circ u$ and $y\circ v$ are independent uniform words of weight
$m$. Condition on $D,i,j$. To match $i$, the first word uniquely determines
the second via $g_i^{-1}$. To match both plans the first must also be fixed by
$g_i^{-1}g_j$. Counting the possible first words proves both identities,
including the cases $m=0,d$.

Conjugating $g_i^{-1}g_j$ by $A_j$ gives
\begin{equation}\label{eq:uv}
      A_j^{-1}(g_i^{-1}g_j)A_j
         =\underbrace{(A_j^{-1}A_i)}_{U}\,
          \underbrace{(B_i^{-1}B_j)}_{V}.
\end{equation}
Conjugation preserves $N_m$. We next determine the law of $U,V$ by
fixing only the internal option indices of $i,j$, leaving the store
and all tip orders random.

\begin{lemma}\label{lem:law}
On each side start at the root. Keep a split and visit both children if
the two option indices coincide. Stop at a disagreement or at a tip.
The stopping blocks form partitions $\Pp,\Qq$ of $S$ on the two sides.
Conditional on the fixed indices, $U$ and $V$ are independent uniform
permutations within the blocks of $\Pp$ and $\Qq$, respectively, with
independent shuffles on different blocks.
\end{lemma}
\begin{proof}
At a tip the two independent uniform orders have uniform relative
permutation. At an internal node write each order as its stored permutation
composed with the direct sum of its two child orders. Equal indices cancel
the common stored permutation. The two relative child orders are
independent by construction. With unequal indices we may fix the child
orders. The two stored permutations remain independent and uniform on
the whole node, so the relative order is uniform there. This proves
the assertion by induction. The stores and plan choices on the two
sides are independent.
\end{proof}

A useful check is the diagonal $i=j$. If the complete plans coincide,
then $g_i^{-1}g_j$ is the identity and $N_m=\binom dm$, possibly
exponential in $d$. Replacing the store by an independent draw for the
second plan would miss this term. In Lemma~\ref{lem:law} the tip
orders are still random. We have fixed only the internal indices, so
the diagonal contribution from equal tip orders is included in their
average.

Thus the remaining task is to estimate fixed words for a product of two
block permutations. We first sum over all weights and then recover the
factor lost by that summation.

\newpage
\sect{Counting fixed words on an overlap tree}\label{sec:tree}

Fix the partitions in Lemma~\ref{lem:law}. Make one vertex for each
block of each partition and one edge for every nonempty intersection of
opposite blocks. Let $s_a$ denote the size of vertex block $a$ and
$r_e$ the size of intersection $e$. The internal cuts of $\Pp$ lie at
multiples of three and those of $\Qq$ at $-2^h$ modulo three. They are
disjoint. Scanning from left to right starts with one edge. Each new
boundary changes just one block and attaches a fresh vertex by one edge.
The graph is therefore a tree.

\begin{lemma}\label{lem:product}
For independent uniform block shuffles $U,V$ as above,
\begin{equation}\label{eq:tree}
    \sum_{m=0}^d\mathbb E N_m(UV)
       = W(\Pp,\Qq):=\frac{\prod_a(s_a+1)}{\prod_e(r_e+1)} .
\end{equation}
\end{lemma}

\begin{proof}
Double the slot set and define a permutation $\Phi$ by
\[
    (L,t)\mapsto(R,U(t)),\qquad (R,t)\mapsto(L,V(t)).
\]
A word fixed by $\Phi$ has the form $(w\circ U,w)$ with $w\circ UV=w$.
This is a bijection, doubling the weight. In particular the left side
of \eqref{eq:tree} counts all fixed words of $\Phi$ in expectation.

In a specified doubled word let block $a$ contain $j_a$ ones. The
shuffle there must send its colors to the opposite copy of the same
slots. If the opposite target count differs from $j_a$, the probability
is zero. Otherwise it is $1/\binom{s_a}{j_a}$. Multiply over independent
blocks. To sum this product, sample a word at each vertex independently
by choosing its count uniformly from $0,\ldots,s_a$ and then its positions
uniformly. The required sum is $\prod_a(s_a+1)$ times the probability
that all source and target counts agree.

Orient each edge from left to right and give it the difference between
the two counts on its intersection. The vertex conditions say that this
flow has zero divergence. On a tree every such flow vanishes, as one
sees by removing leaves. Thus the counts must agree separately on
every edge.

For a vertex sampled as above, the count on any $r$ specified positions
is uniform on $0,\ldots,r$. Indeed deleting one of $s$ positions leaves
count $j$ with probability
\[
             \frac{1}{s+1}\left(\frac{s-j}{s}+\frac{j+1}{s}\right)
             =\frac{1}{s},\qquad 0\le j<s.
\]
The remaining positions are exchangeable, so we can repeat the deletion.
Fix all words except the word at a leaf. Agreement on the incident
edge $e$ has probability $1/(r_e+1)$ for every parent word. Summing
over the leaf therefore leaves the product law on the remaining
vertices unchanged. Iteration gives \eqref{eq:tree}.
\end{proof}

\newpage
\head{Relation to earlier counting results.}
The total in \eqref{eq:tree} is also the expected value of
$2^{\#\mathrm{cycles}(\Phi)}$. It follows from the circuit-partition
identity of Moore and Russell \cite[Theorem 2 and Lemma 1]{mr}. Replace
each intersection by $r_e$ arcs in each direction. The local pairings of
incoming and outgoing arcs are the block shuffles. At dimension two, after
division by $\prod_a s_a!$, their formula gives the vertex factors
$s_a+1$ times the mean of $\prod_{e=ab}|\langle z_a,z_b\rangle|^{2r_e}$
for independent uniform complex unit vectors. Integrating leaves gives
the same edge factors $1/(r_e+1)$. We need a further bound for a
\emph{specified} weight.

\begin{lemma}\label{lem:type}
For any block of size $T$ on either side and any $m$,
\[
              \mathbb E N_m(UV)\le \frac{W(\Pp,\Qq)}{T+1}.
\]
\end{lemma}

\begin{proof}
In the doubled permutation fix every shuffle except that of the chosen
block. Remove its $T$ outgoing arrows. The remaining partial permutation
consists of cycles and $T$ directed paths, each starting at a missing
target and ending at a missing source. A vertex missing both arrows
counts as a path of length one in vertices. The missing bijection is
uniform over all $T!$ completions.

Fix colors on the cycles, constant on each. A candidate fixed word must
also be constant along each path. Choose a subset $J$ of the paths
to color one. A completion preserves these colors with probability
\[
       \frac{|J|!\,(T-|J|)!}{T!}=\binom{T}{|J|}^{-1}.
\]
Summing over all $J$ gives $T+1$. For total weight $2m$, the sum
of the vertex counts of the paths in $J$ is prescribed. All these counts
are positive, so the admissible subsets form an antichain. A uniform
random ordering of the paths has $J$ as a prefix set with the displayed
probability, and at most one admissible set can be a prefix. Thus the
restricted sum is at most one, by the usual permutation proof of the
antichain inequality \cite{lubell,bz}.

Sum over the cycle colors and average over the fixed shuffles. The
weight-doubling bijection in Lemma~\ref{lem:product} gives the result.
\end{proof}

Write $k_L=|\Pp|-1$ and $k_R=|\Qq|-1$ for the numbers of retained
splits. The largest left block has $T\ge d/(k_L+1)$. In particular
\begin{equation}\label{eq:gain}
       \mathbb E N_m(UV)\le\frac{k_L+1}{d+1}\,W(\Pp,\Qq).
\end{equation}
All means in this section are conditional on the internal plan indices.
The denominator $d+1$ will cancel the entire initial value of $W$.

\newpage
\sect{The cost of a split}\label{sec:cost}

\begin{lemma}\label{lem:grid}
For the two partitions produced by any pair of internal plans,
\begin{equation}\label{eq:price}
             W(\Pp,\Qq)\le(d+1)\,2^{k_L}(9/4)^{k_R}.
\end{equation}
\end{lemma}

\begin{proof}
Start with one block on each side, giving $W=d+1$. Insert the retained
splits in decreasing order of original interval length $2H$, placing left
splits before right splits at a tie. Ancestors come first. Let a split
have child lengths $a,b\le H$ after clipping. Its midpoint lies inside
one opposite block, since internal boundaries never coincide. Exactly
one old intersection is split, into lengths $r\le a$ and $s\le b$.
By \eqref{eq:tree} the multiplier is
\[
         \frac{f(a,b)}{f(r,s)},\qquad
         f(x,y)=\frac{(x+1)(y+1)}{x+y+1}.
\]

For a left split the earlier right boundaries lie on
$-M/3+2H\mathbb Z$. The midpoint is an odd multiple of $H$.
There is at most one such boundary strictly inside the node. Its
distance from the midpoint is at least $H/3$, since $M/H$ is a power
of two. Reflecting if needed gives
\[
                 r\ge\min(a,H/3),\qquad s=b.
\]
For a right split below its root the earlier left boundaries lie on
$H\mathbb Z$. The midpoint is $-M/3$ plus an odd multiple of $H$.
Its distances to the nearest lattice points are $H/3$ and $2H/3$
in some order. Up to reflection we have
\[
            r\ge\min(a,H/3),\qquad s\ge\min(b,2H/3).
\]
The right root goes first and has $r=a$, $s=b$ if it splits.
Missing boundaries can only increase the available lengths. The minima
account for clipping at both ends.

The function $f$ is increasing in each argument. Put $t=\min(a,H/3)$.
For both sides the first factor satisfies
\[
       \frac{f(a,b)}{f(t,b)}
        =1+\frac{(a-t)b}{(t+1)(a+b+1)}\le 2.
\]
Indeed if $a>t$ then $t=H/3$, $a-t\le 2a/3$ and $2ab\le H(a+b)$.
For a right split we also have
\[
       \frac{f(t,b)}{f(t,s)}
        =1+\frac{(b-s)t}{(s+1)(t+b+1)}\le\frac98 .
\]
If $b>s$ then $s\ge2H/3$, $b-s\le b/3$ and
$4tb\le H(t+b)$ since $3t\le H$ and $b\le H$. The left multiplier
is at most two and the right multiplier at most $2\cdot9/8$. Multiplying
over the retained splits proves \eqref{eq:price}.
\end{proof}

\newpage
\sect{From two plans to one family}\label{sec:close}

We now average over the internal indices. On a tree with $b$ options
let $K$ count the retained splits for two independent plans. For $c>0$
write
\[
             F=\mathbb E[c^K],\qquad G=\mathbb E[(K+1)c^K].
\]
Both values are one at a tip. An option mismatch at the root gives
$K=0$. With probability $1/b$ the options agree, in which case
$K=1+K_1+K_2$ with independent child counts. Hence at an internal node
\begin{equation}\label{eq:rec}
    F=\frac{b-1+c F_1F_2}{b},\qquad
    G=\frac{b-1+c(G_1F_2+F_1G_2)}{b}.
\end{equation}
The following bounds hold on every finite tree.
\begin{center}
\begin{tabular}{@{}lcccc@{}}
\toprule
Side & Options $b$ & Cost $c$ & Bound on $F$ & Bound on $G$\\
\midrule
Left & 7 & 2 & $3/2$ & 6\\
Right & 8 & $9/4$ & $14/9$ & 7\\
\bottomrule
\end{tabular}
\end{center}
Indeed both right sides of \eqref{eq:rec} are increasing in the child
values and substitution of the indicated bounds gives equality. To see
where the option counts come from, an invariant upper bound $u$ for $F$
requires $cu^2-bu+b-1\le0$. A bound for $G$ then needs $2cu<b$.
For $c=2$ and $9/4$, respectively, seven and eight are the smallest
integers $b\ge2$ for which both conditions can hold.

The two sides use independent plans. Combining \eqref{eq:uv}, \eqref{eq:gain}
and \eqref{eq:price} gives, uniformly in $m$,
\begin{equation}\label{eq:final}
  \mathbb E_{D,i,j} N_m(g_i^{-1}g_j)
   \le \mathbb E[(k_L+1)2^{k_L}]\,\mathbb E[(9/4)^{k_R}]
   \le 6\cdot\frac{14}{9}=\frac{28}{3}<10.
\end{equation}

\begin{proof}[Proof of Theorem~\ref{thm:main}]
By Cauchy--Schwarz, \eqref{eq:mom} and \eqref{eq:final},
$\Pr(Z>0)\ge(\mathbb E Z)^2/\mathbb E Z^2\ge 1/10$.
Take $10(2d+1)$ independent trials and include all their prefix sets.
There are at most $2^{2d}$ pairs of words. A union bound gives
\[
  \Pr(\text{some equal-weight pair is missed})
       \le 2^{2d}(9/10)^{10(2d+1)}<\exp\bigl(-2d(1-\ln 2)\bigr).
\]
This is the amplification of \cite[Lemma 6]{flsy} applied with separate
relabelings within the sides.

A prefix of length $j$ uses $\lceil j/2\rceil$ left and
$\lfloor j/2\rfloor$ right labels. By Lemma~\ref{lem:prefix} each
length in a trial costs at most $(8\cdot 7^h)(8\cdot8^{h+1})=512\cdot56^h$
sets. Thus the union has size at most
\begin{equation}\label{eq:size}
            5120(2d+1)^2\,56^h=O(n^{2+\log_2 56}),
\end{equation}
since $2^h\le d$. Every matched pair gives all prefixes of its own
chain in this union. The sampling and listing costs are detailed below.
\end{proof}

\newpage
\sect{Construction, checks and open questions}\label{sec:questions}

\head{Listing the family.}
There is no need to enumerate complete plans. Generate the two stores
from the root down, passing on the permuted labels. On the larger tree
there are at most $\sum_{j=0}^{h+1}16^j$ node copies, and even storing
a full list of $d$ labels per option costs only polynomial space.
For each requested length follow the boundary child of each option,
as in Lemma~\ref{lem:prefix}. At depth $j$ this visits at most $b^j$
nodes, even if different options give the same set. Apply the trial's
relabelings $u,v$ and form the unions of left and right prefixes at
the prescribed lengths. Every such combination extends to a joint plan.
The count in \eqref{eq:size} bounds even the number of candidates before
deduplication. Sorting their $n$-bit incidence vectors takes polynomial time.

Uniform permutations can be drawn by selecting successive unused
positions with unbiased random bits. For a choice among $a>1$ positions
draw $\lceil\log_2 a\rceil$ bits, rejecting numbers at least $a$. The
failure probability per attempt is at most $1/2$. Cap each selection at
$n$ attempts and output the empty family on any timeout. There are
polynomially many selections. Coupling with the uncapped process adds
only $\exp(-\Omega(n))$ to the failure probability. This construction
gives no efficient test that a particular random draw covers all signings.

\head{Two small diagnostics.}
At $d=4$ the only possible left split has lengths $3,1$ and the right
split has lengths $1,3$. If either side stops at its root, the product
is uniform on all four slots and the mean fixed count is one at each
weight. If both split, \eqref{eq:tree} gives $W=16/3$. At weight one
the mean is $10/9$, obtained by summing over slots $t$ the chance that
$V(t)=U^{-1}(t)$. Complementation gives the same value at weight
three and subtraction gives it at weight two. Both splits occur with
probability $1/56$. Thus each nonconstant weight has mean $505/504$.

For example, the two endpoint slots each contribute $1/3$ to the
mean at weight one. At each of the two interior slots, the possible
images of the two independent shuffles overlap in two out of three
positions. The contribution there is $2/9$, giving
$2/3+4/9=10/9$.

The stagger also matters quantitatively. Split eight slots into two
equal blocks on the left, then use the identical split on the right.
The second split creates a second component. The mean total fixed count
increases from $9$ to $25$, a multiplier of $25/9>9/4$. The bound in
Lemma~\ref{lem:grid} cannot be applied one split at a time to aligned grids.

\head{The gap in size.}
For each $2\le j\le n-2$, the size-$j$ sets in any solution must
contain, for every $d$-set $Y$, some $A$ with
$\big||Y\cap A|-j/2\big|\le1/2<1$. Theorem 1.3 of the preprint
of Alon, Kumar and Volk \cite{akv}, with $\tau=1$, forces $\Omega(n)$
sets per such layer. Summing gives $\Omega(n^2)$ even without
prescribing sides. Can one approach this scale while respecting nesting?

\head{Further questions.} Can a deterministic polynomial-time algorithm choose the
collections? A separate question is whether one can exploit additional
algebraic constraints linking the coefficient matrices of different
partitions. Corollary~\ref{cor:rank} rules out relying on their full
ranks alone.

\newpage
\sect{Verification scope}\label{sec:verification}

Lean verifies the existence and size assertions of Theorem~\ref{thm:main}.
Given a partition of $X$ into two equal, nonempty sides,
\texttt{ChainFinal.balanced\_chains} proves that one family of at most
$20480\,n^{2+\log_2 56}$ sets works for all balanced signings. It checks
both endpoints, nesting, every prefix size and discrepancy, and the
side of each insertion.

\begin{itemize}
\raggedright\setlength{\itemsep}{1pt}
\item \texttt{ChainDraw.put} pairs one shared collection with two
independent plans by assigning a separate permutation at every tip of
every option copy to each plan. Unused choices are retained in the
bijection.
\item \texttt{ChainGrid.grids} constructs both clipped trees.
\texttt{ChainScan.shape} identifies the overlap tree and
\texttt{ChainScale.product} proves the bound in \eqref{eq:price}.
\item \texttt{ChainAssembly.finite\_family} combines these results with
the moment and covering arguments to give \eqref{eq:size}. The final
step uses $2^h\le d$ and $(n+1)^2\le 4n^2$.
\end{itemize}

The proof of Corollary~\ref{cor:rank} and the analysis of the randomized
construction's running time and success probability are on paper. The
\href{https://doi.org/10.5281/zenodo.25281707}{supplement} includes the Lean sources,
a guide to the declarations, a kernel replay driver and finite checks.

\head{Acknowledgment.}
The author supplied the main mathematical ideas. AI assisted with proofs, literature review, writing and computational checks.

\begingroup
\small
\renewcommand{\refname}{\texorpdfstring{\refnamefont{References}}{References}}

\endgroup
\end{document}